\documentclass[sigconf,nonacm]{acmart}
\usepackage[utf8]{inputenc}
\setcopyright{none}
\usepackage{etoolbox}
\makeatletter
\patchcmd{\@secfont}{\MakeTextUppercase}{}{}{}
\makeatother

\newcommand{\preprintvenue}{Findings}
\newcommand{\preprintfooter}{%
  \par\vskip 5pt\hrule height 0.4pt\relax
  \vskip 3pt\noindent\textit{AAMAS '27, Hanoi, Vietnam}\par}
\newcommand{\preprintreference}{%
  \par\vskip 5pt\noindent
  \begin{minipage}{\columnwidth}
    \small
    \textbf{ACM Reference Format:}\par
    Xiaoli Han, Jianxin Wang, Xiaolin Xu, and Donghao Zhu. 2027.
    Buyer Agents against AI Pricing Monocultures: Prompt Optimization in Multi-Agent Markets.
    Accepted for publication in the \textit{\preprintvenue{} of the 26th
    International Conference on Autonomous Agents and Multiagent Systems
    (AAMAS~'27)}, May~3--7, 2027, Hanoi, Vietnam.
  \end{minipage}\par\newpage}
\usepackage{mathtools}
\usepackage{booktabs}
\usepackage{tabularx}
\usepackage{enumitem}
\usepackage{graphicx}
\usepackage{xcolor}
\usepackage{silence}
\setlist[itemize]{nosep,leftmargin=*,topsep=2pt,partopsep=0pt}
\setlist[enumerate]{nosep,leftmargin=*,topsep=2pt,partopsep=0pt}
\newtheorem{proposition}{Proposition}
\newtheorem{corollary}{Corollary}
\newtheorem{lemma}{Lemma}

\newcommand{\HH}{\mathsf{H}}
\newcommand{\LL}{\mathsf{L}}
\newcommand{\E}{\mathbb{E}}
\newcommand{\Prb}{\mathbb{P}}
\newcommand{\ind}{\mathbf{1}}

\title{Buyer Agents against AI Pricing Monocultures: Prompt Optimization in Multi-Agent Markets}

\author{Xiaoli Han}
\affiliation{%
  \department{Business School}
  \institution{Nanjing University}
  \city{Nanjing}
  \country{China}}
\email{xiaolihan5-c@my.cityu.edu.hk}

\author{Jianxin Wang}
\affiliation{%
  \department{School of Economics and Management}
  \institution{Taiyuan University of Technology}
  \city{Taiyuan}
  \country{China}}
\email{wangjianxin@tyut.edu.cn}

\author{Xiaolin Xu}
\affiliation{%
  \department{School of Business}
  \institution{Nanjing University}
  \city{Nanjing}
  \state{Jiangsu}
  \country{China}}
\email{xuxl@nju.edu.cn}

\author{Donghao Zhu}
\authornote{The authors are listed alphabetically by family name. 
Xiaoli Han, Jianxin Wang, and Donghao Zhu contributed equally to this work and share first authorship. 
Donghao Zhu is the corresponding author.\preprintfooter}
\affiliation{%
  \department{Institute of Business Sciences}
  \institution{University of Tsukuba}
  \city{Bunkyo-ku}
  \state{Tokyo}
  \country{Japan}}
\affiliation{%
  \institution{University of Tokyo Market Design Center}
  \city{Bunkyo-ku}
  \state{Tokyo}
  \country{Japan}}
\email{zhu.donghao.gt@u.tsukuba.ac.jp}

\begin{document}

\begin{abstract}
\small
Autonomous AI agents are increasingly participating in market transactions, yet research on algorithmic pricing has largely focused on seller-side agents, with comparatively limited attention to autonomous buyers. We study how autonomous buyer agents reshape market dynamics when multiple seller agents rely on a shared foundation model. Because seller agents share a model state that evolves through performance-driven learning, their pricing decisions can become correlated and reinforce high-price behavior. We introduce an autonomous procurement agent that strategically searches over prompts to sellers’ language interfaces before requesting binding quotes, increasing the likelihood of lower-price quotes without altering verified transaction information. We characterize how buyer-side prompt optimization, under different levels of buyer adoption, changes the long-run learning dynamics of the shared seller model. We show that optimizing prompts on a larger number of seller interfaces monotonically weakens the tendency of the model to reinforce high prices and that sufficiently effective prompt optimization eliminates the stable high price equilibrium. We further model the foundation-model provider’s defense decision as a Stackelberg game and study the impact of imperfect transfer when buyer agents optimize surrogate models. The results show that the same language interface that can facilitate coordination between seller agents can also provide autonomous buyers with a mechanism to counteract algorithmically reinforced pricing dynamics.
\end{abstract}



\maketitle
\preprintreference

\section{Introduction}

Large language models are increasingly deployed as autonomous agents on both sides of transactions. Recent systems allow buyer and seller agents to exchange offers, negotiate terms, and complete purchases \cite{bianchi2024negotiationarena,deng2024bargaining,xia2024bargaining,zhu2025automated,liu2026agenticpay, xu2026parallelism}. This development raises a new concern for competition: when multiple sellers rely on the same or closely related foundation models to make pricing decisions, their LLM-based agents may systematically produce correlated pricing recommendations even without directly communicating with one another. Such coordination-like behavior can arise when a common model generates similar responses across seller interfaces and subsequently learns from the economic outcomes of those responses. In particular, if high-price recommendations happen to yield higher conditional profits, performance-driven updating can increase the model's tendency to generate high prices in future transactions. When the resulting recommendations are sufficiently correlated across sellers, buyers may increasingly encounter high prices simultaneously, weakening the competitive benefit of comparing multiple sellers. The resulting market outcome can therefore resemble collusive pricing: sellers repeatedly charge supracompetitive prices, not because they explicitly agree on prices, but because their shared model creates a common, self-reinforcing pricing tendency.

Cao and Hu study this mechanism in a model of pricing monoculture, showing how a shared foundation model can generate endogenous correlations among otherwise independent seller decisions \cite{cao2026monoculture}. Their model captures this process with two variables: a high-price propensity $\theta$ and an output fidelity parameter $\rho$. 
\begin{figure*}[t]
  \centering
\includegraphics[width=\textwidth]{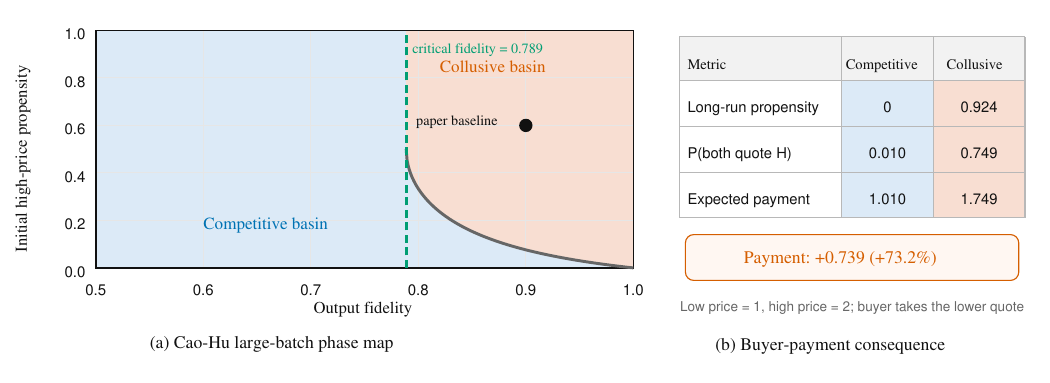}
  \caption{Shared-model pricing benchmark without buyer intervention.}
  \Description{Panel A maps output fidelity and the initial high-price propensity into competitive and collusive basins. Panel B compares the long-run state, the chance that both sellers quote high, and the buyer's expected procurement payment.}  \label{fig:benchmark-risk} \end{figure*} Figure~\ref{fig:benchmark-risk} summarizes their benchmark and its implications for buyers. Panel~A shows that below the critical fidelity threshold $\rho_c=0.789$, all initial conditions converge to competitive pricing, whereas above it the shared model becomes bistable: Initial propensities below the unstable boundary $\theta_-(\rho)$ converge to the competitive state, while those above it converge to the stable high-price state $\theta_+(\rho)$. Our benchmark, $(\rho,\theta_0)=(0.9,0.6)$, lies in the latter region and therefore converges to $\theta_+=0.9239$. Panel~B translates this seller-side learning outcome into buyer consequences. With $p_L=1$, $p_H=2$, and the buyer selecting the lower of two binding quotes, expected payment increases from $1.010$ at the competitive rest point to $1.749$ at the supracompetitive rest point. Thus, shared-model correlation weakens the protection that buyers would ordinarily obtain by comparing multiple sellers. The underlying intuition is that seller recommendations become positively correlated because they are generated from a common latent pricing mode. When output fidelity is sufficiently high, joint high-price recommendations become frequent enough, and recommendation mismatches sufficiently rare, that high-price recommendations earn higher conditional profits and are reinforced through performance-driven retraining, creating a self-reinforcing feedback loop. In this benchmark, however, buyers remain passive and cannot influence either the generated quotes or the subsequent learning process. This motivates our central question: 
\begin{center}
\emph{Can an autonomous buyer intervene through sellers' language interfaces to weaken this feedback loop and steer the market back toward competitive pricing?}
\end{center}

We introduce an autonomous buyer agent with a new form of demand-side prompt optimization. Before requesting any binding quote, the buyer searches an offline black-box copy or surrogate of the seller pricing model, comparing prompts that express the same verified product and transaction information while seeking formulations more likely to elicit low-price responses. Following the two-seller benchmark of Cao and Hu~\cite{cao2026monoculture}, the buyer then optimally decides whether to submit the optimized prompt to neither, one, or both seller interfaces, incurring a search cost for each targeted interface. Unlike ordinary bargaining, this procedure does not infer seller costs, values, or private types. Instead, it operates on the pricing model's input--output mapping to alter the distribution of quoted prices, requiring neither access to model weights nor fine-tuning~\cite{cheng2023blackbox,yang2023opro}. Our buyer model relies on two assumptions. First, \textit{directional prompt steerability}: Search converts a would-be high quote into a low quote with probability \(\lambda\). At \(\lambda=0\), the buyer cannot affect the quote. Second, \textit{performance-driven model updating}: Following Cao and Hu's model, the shared model increases the probability of outputs with higher estimated conditional profits~\cite{cao2026monoculture}. Without this update, prompts may change current quotes but cannot change the model's long-run pricing state. The buyer's intervention therefore links immediate procurement savings to the profit feedback that shapes future pricing.

In Figure 1, (a) The large-batch Cao--Hu outcomes for \(r=1.5\). The marked baseline starts above \(\theta_-(\rho)\) and converges to \(\theta_+\).  (b) At \(\rho=0.9\), we set \(p_L=1\) and \(p_H=2\), and the buyer selects the lower of two binding quotes. Its expected payment is \(1.010\) at \(\theta=0\) and \(1.749\) at \(\theta_+\).  Following Cao and Hu~\cite{cao2026monoculture}, a ``collusive basin'' means convergence to a supracompetitive-price rest point. It does not imply seller communication or a legal finding.
  
This paper makes three contributions. First, we extend pricing-monoculture models by introducing an active demand-side agent into a market where sellers share a common pricing model. Unlike passive buyers that respond to posted prices, our buyer agent changes the seller model's output distribution through prompt optimization while leaving seller types, payoffs, and model parameters unchanged. Second, we characterize the buyer's targeting problem and its impact on long-run learning dynamics. We show that targeting additional seller interfaces monotonically reduces the model's drift toward high prices. When both interfaces are targeted, sufficiently effective prompt optimization eliminates the positive-drift region and the stable high-price state. Third, we identify two dimensions of buyer-side prompt capability, namely breadth and depth. Although different breadth--depth combinations can generate identical long-run learning dynamics, they may lead to different short-run procurement outcomes. We further study provider defense as a Stackelberg game and analyze imperfect prompt transfer from surrogate models. Together, our results show that autonomous buyers can influence not only current procurement outcomes but also the future evolution of shared seller models.

\section{Related Work}

\paragraph{AI pricing.}
Reinforcement-learning sellers can learn high prices without direct communication \cite{calvano2020pricing}. LLM pricing agents show similar behavior \cite{fish2024collusion}. Cao and Hu find a shared-model phase transition \cite{cao2026monoculture}. Keppo et al.\ study seller differences, while Tian studies seller-side prompt optimization \cite{keppo2026fragility,tian2026prompt}. We study buyer-side prompt search and its effect on the shared learner.

\paragraph{Buyer--seller agents.}
Early work studied how software agents learn from opponents’ bids in automated negotiation~\cite{chari2007multiissue}. More recent work has investigated LLM-based agents in buyer–seller interactions~\cite{bianchi2024negotiationarena,deng2024bargaining,xia2024bargaining,zhu2025automated,bergemann2026bilateral}, including multi-task purchasing under private constraints~\cite{liu2026agenticpay}. These systems primarily use language to exchange offers, counteroffers, and acceptance decisions. Related research further links communication and experience to bargaining outcomes~\cite{backus2026communication} and examines how consumers can manipulate data used for personalized pricing~\cite{li2023beating}. In contrast, our buyer does not negotiate over private values or alter the underlying transaction facts. Instead, it searches over semantically equivalent prompts and issues a single binding request. We study how this prompt-level intervention affects both sellers’ output probabilities and the subsequent learning dynamics induced by pooled profits.

\paragraph{Prompt search and defense.}
Black-box prompt optimizers search for inputs that improve a chosen objective without changing model weights \cite{cheng2023blackbox,yang2023opro}. The offline probes are not binding, and only the final quotes enter the model's feedback data. Methods that give system instructions priority can reduce a user's ability to steer an LLM interface \cite{wallace2024hierarchy}. We ask when a provider that anticipates the buyer's optimal search choice will pay to normalize prompts. Our analysis connects prompt-search efficacy and cost to both buyer targeting and the provider's defense incentives.

\section{Model}
\label{sec:model}

\subsection{Shared-model benchmark}
Building on the shared-model pricing framework of Cao and Hu~\cite{cao2026monoculture}, we consider a symmetric duopoly pricing environment in which two sellers compete through a shared AI pricing model. Each seller ultimately adopts one of two possible pricing outputs, a high-price output \(H\) or a low-price output \(L\). The one-period payoff structure is given as follow.

\[
\begin{array}{c|cc}
 & H & L\\
\hline
H&(2r,2r)&(r,2+r)\\
L&(2+r,r)&(2,2)
\end{array}
\]

where \(r\in(1,2)\) captures the relative profitability of high pricing. Because \(2+r>2r\) and \(2>r\), low pricing \(L\) strictly dominates high pricing \(H\) in the one-period game. However, both sellers prefer the joint high-price outcome \((H,H)\) to the competitive outcome \((L,L)\), since \(2r>2\).

\paragraph{Shared AI model and latent pricing state.}
Following Cao and Hu \cite{cao2026monoculture}, both sellers rely on the same AI model to generate pricing outputs. Sellers do not directly choose \(H\) or \(L\); instead, the shared model produces stochastic recommendations according to an internal latent state. At each pricing round, conditional on the current model state, the shared model draws a latent mode $M\in\{H,L\}$, where $\Pr(M=H)=\theta$. The latent mode represents the model's current pricing tendency: \(M=H\) indicates a high-price mode, whereas \(M=L\) indicates a low-price mode. Thus, \(\theta\) captures the model's propensity to generate high-price recommendations.

Conditional on \(M\), each seller output follows the shared mode with probability \(\rho\in(1/2,1]\), which we call output fidelity: $\Pr(S_i=M|M)=\rho .$ The two seller outputs are conditionally independent given the latent mode. Although outputs are independent conditional on \(M\), they become positively correlated unconditionally because both sellers respond to the same hidden state. And as shown in formulas (1) - (3).
\begin{equation}
m(\theta)=(1-\rho)+(2\rho-1)\theta \\
\end{equation}
\begin{equation}
A(\theta)=(1-\rho)^2+(2\rho-1)\theta \\
\end{equation}
\begin{equation}
C(\theta)=A(\theta)-m(\theta)^2
           =\theta(1-\theta)(2\rho-1)^2  
\end{equation}

Here, \(m\) is one seller's probability of a high price. The term \(A\) is the baseline probability of \((\HH,\HH)\). The term \(C\) is the covariance created by the common mode. The full joint distribution as shown in formulas (4) - (6).
\begin{equation}
\Prb(\HH,\HH)=\theta\rho^2+(1-\theta)(1-\rho)^2=A(\theta) \\
\end{equation}
\begin{equation}
\Prb(\HH,\LL)=\Prb(\LL,\HH)=\rho(1-\rho) \\
\end{equation}
\begin{equation}
\Prb(\LL,\LL)=\theta(1-\rho)^2+(1-\theta)\rho^2 \\
\end{equation}

Changing \(\theta\) shifts probability between the two matched outcomes, while the mismatch probability stays fixed, and as (7).
\begin{equation}
\Prb(S_1=S_2)=\rho^2+(1-\rho)^2
\label{eq:agreement}
\end{equation}

Thus, \(\rho\) controls both agreement across seller interfaces and how closely each seller follows the shared mode. The benchmark has no separate consistency parameter. Its cross-seller consistency comes from fidelity \(\rho\) to the same hidden draw. By contrast, \(\theta\) controls how often the model draws the high mode.

\subsection{Buyer capability and timing}

\textbf{Assumption 1, Directional prompt steerability.}
Before requesting binding quotes, the buyer may optimize a prompt on an offline black-box copy of the shared model. The prompt contains only verified facts. Let \(x_i\in\{0,1\}\) indicate whether seller interface \(i\) is targeted. At a targeted interface, the optimized prompt converts a baseline \(\HH\) output into \(\LL\) with probability \(\lambda\in[0,1]\). Conditional on the shared mode and baseline outputs, conversion events are independent across targeted interfaces. The prompt never converts \(\LL\) into \(\HH\). Black-box prompt optimization can search over inputs without model weights or fine-tuning \cite{cheng2023blackbox,yang2023opro}. It does not establish that this search lowers prices in a real seller model. We therefore treat the one-way price effect as a reduced-form assumption. At \(\lambda=0\), the buyer is passive. The learning-score formulas use \(0<\lambda<1\); Endpoint cases are interpreted as shown in formula (8).
\begin{equation}
a_i=1-\lambda x_i,\qquad a=1-\lambda \
\end{equation}

The resulting output kernel as shown in formula (9).
\begin{equation}
\left\{
\begin{aligned}
\Prb(S_i=\HH\mid M=\HH,x_i) &= a_i\rho,\\
\Prb(S_i=\HH\mid M=\LL,x_i) &= a_i(1-\rho).
\end{aligned}
\right.
\label{eq:kernel}
\end{equation}

The parameter \(\lambda\) is not a second fidelity parameter. Fidelity creates symmetric errors around the shared mode, so its two conditional high-price probabilities sum to one. After targeting, the probabilities in \eqref{eq:kernel} sum to \(a_i<1\), because steering only moves outputs from \(\HH\) to \(\LL\). The induced quote distribution as shown in formulas (10)-(13).
\begin{equation}
\Prb(\HH,\HH)=a_1a_2A \\
\end{equation}
\begin{equation}
\Prb(\HH,\LL)=a_1m-a_1a_2A \\
\end{equation}
\begin{equation}
\Prb(\LL,\HH)=a_2m-a_1a_2A, \label{eq:targetjoint}\\
\end{equation}
\begin{equation}
\Prb(\LL,\LL)=1-a_1m-a_2m+a_1a_2A \\
\end{equation}

This distribution gives an observable pattern.The above equations characterize the joint distribution of the two quoted prices following targeting. Here, \(H\) and \(L\) denote high and low quotes, respectively. The parameter \(\lambda\) captures the dependence associated with the shared mode rather than representing a second parameter of fidelity. Since the steering mechanism only shifts outputs from \(H\) to \(L\), the targeting procedure reduces the probability mass associated with high-price and reallocates it towards low-price.
\begin{lemma}[Kernel signature]
\label{lem:signature}
Targeting changes seller \(i\)'s high-price probability from \(m\) to \(a_im\). It changes cross-seller covariance from \(C\) to \(a_1a_2C\). If the buyer targets only one interface, the two sellers have different high-price probabilities. They still use the same baseline model and fidelity.
\end{lemma}
The claim follows directly from \eqref{eq:buyercost}. A change in \(\theta\) shifts both sellers' high-price probabilities in the same direction, while targeting one interface creates a one-sided difference. This pattern can help distinguish buyer intervention from a change in the hidden model state. And as shown in formula (14).

\begin{equation}
J_B(k;\theta)=p_L+d\,a^kA(\theta)+k\chi \label{eq:buyercost}
\end{equation}

The timing is as follows. The provider first chooses the defense studied in Section~\ref{sec:defense}; the benchmark has no defense. The shared state \(\theta\) is public. The buyer pays \(\chi>0\) for each interface that it targets and runs private, nonbinding offline probes. It then sends one binding prompt to each interface and buys at the lower quote. The buyer pays \(p_L\) if at least one quote is \(\LL\), and otherwise pays \(p_H>p_L\). Finally, seller payoffs from enter the shared model's feedback data. Let \(d=p_H-p_L>0\) be the high--low price gap and let \(k=x_1+x_2\) be the number of targeted interfaces. Because \(\Prb(\HH,\HH\mid k)=a^kA(\theta)\), the buyer's expected procurement cost is shown in \eqref{eq:buyercost}.

\subsection{Black-box prompt search versus ordinary bargaining}
\label{sec:capability}

Before entering the market, the buyer tests prompts on a black-box model copy and searches for wording that makes a high quote less likely. The search may use an evolutionary algorithm, a bandit method, or a model-guided method. Our theory needs only its final success probability \(\lambda\) and cost \(\chi\). All test queries run offline; only the binding prompt and final transaction enter the seller model's feedback data.

The black-box object. Let \(\xi\) collect the verified product, quantity, delivery, and transaction facts. Let \(\mathcal{Q}(\xi)\) be the prompts that express the same facts. A pricing rule is \emph{semantically invariant} if every \(\varphi\in\mathcal{Q}(\xi)\) gives the same quote distribution. It is \emph{prompt sensitive} if equivalent wording can change that distribution. The optimizer searches for wording with a lower high-quote probability, and \(\lambda\) measures its conditional conversion rate. A semantically invariant rule gives \(\lambda=0\). The same is true for a deterministic rule only when it depends on the verified facts rather than their wording. Repeated probes may estimate \(\theta\) or \(m(\theta)\), but they cannot predict the random mode \(M\) used for a later binding request. We treat \(\theta\) as public and study the behavior of the shared pricing model, not a seller's private economic type.

Prompt search changes only the probability that the deployed model returns \(\HH\) or \(\LL\), and only in the direction \(\HH\!\to\!\LL\).
It leaves the payoff function, economic values, model weights, fidelity \(\rho\), and verified facts unchanged.
The price gap \(d\) is the buyer's saving when intervention prevents the \((\HH,\HH)\) outcome.

Identification in a future deployment study. With provider approval, an evaluator could hold the product, model version, and verified facts fixed. It could randomly assign baseline or optimized prompts. Under \eqref{eq:kernel}, the relative reduction in the high-quote rate, \(1-\Prb(\HH\mid\text{optimized})/\Prb(\HH\mid\text{baseline})\), identifies \(\lambda\). Repeated paired queries could also test the marginal and covariance changes in Lemma~\ref{lem:signature}. We leave this live-model test to future work.

Why this is not ordinary human negotiation. Standard bargaining tries to infer a seller's private cost, minimum price, urgency, or willingness to concede. The buyer then changes its live offers or messages. Our game has no private seller type and no sequence of concessions. The verified facts \(\xi\) remain fixed throughout the search. Before the pricing model generates a binding quote, the buyer searches the mapping \(\varphi\mapsto\Prb(S_i\mid \varphi,\xi,\theta,\rho)\). This changes the model's output probabilities while the verified facts, payoff function, and buyer's willingness to pay stay fixed. It can affect both the current quote and the model's future learning score. A human could in principle run the same procedure. In our setting, the buyer agent automates the offline probes and applies the resulting prompt without inferring a human seller's type. The game differs from ordinary bargaining because the buyer searches the pricing model's input--output mapping rather than the seller's private economic information.

\subsection{Performance-driven model updating}

Assumption 2, performance-driven model updating. Cao and Hu use this term for periodic retraining \cite{cao2026monoculture}. In each batch, the learner logs each binding seller output and its realized profit; the buyer's offline probes are not included. It estimates whether high or low outputs earned more for each seller, averages the two estimates, and moves \(\theta\) up or down. Thus, the shared model updates one hidden propensity, and the sellers do not run separate learners. The benchmark updates the log odds of the high mode according to the relative payoffs of high- and low-price outputs. To first order, this update has the form of a two-action replicator step. We retain this rule but calculate a separate score for each seller because targeting changes each seller's output probability. The update is payoff-monotone, not mechanically positive. The value of \(\theta\) rises when the estimated payoff difference is positive and falls when it is negative. Self-reinforcement therefore occurs only in a positive-drift region.

The two assumptions play different roles. The first is needed to change the current quote. The second links the changed seller profits to \(\theta\). Without this updating rule, optimized prompts may still lower current quotes. However, the drift ordering and phase-transition results may no longer hold.

Let \(\Pi_i\) be seller \(i\)'s realized stage payoff and let \(h_i=a_im\) be its probability of a high output. The symbol \(\ind\{\cdot\}\) is an indicator. Define the seller-specific inverse-probability-weighted score as shown in formula (15).
\begin{equation}
D_i=\frac{\Pi_i}{h_i}\ind\{S_i=\HH\}
    -\frac{\Pi_i}{1-h_i}\ind\{S_i=\LL\}
\label{eq:ipw}
\end{equation}

The inverse-probability weights correct for the fact that targeting changes how often high and low outputs are observed. Its expectation is the conditional payoff difference \(\Delta_i=\E[\Pi_i\mid S_i=\HH]-\E[\Pi_i\mid S_i=\LL]\) Equation~\eqref{eq:ipw} gives a one-sample estimate of this difference. A real learner could estimate the same quantity from its output and profit logs; it need not observe the buyer's offline probes. A system that instead pools raw payoffs without conditioning on its own output follows a different rule, so the drift ordering below may fail.

Let \(\boldsymbol{x}=(x_1,x_2)\), and let \(n\) index retraining rounds. The variable \(z_n=\log[\theta_n/(1-\theta_n)]\) is the log odds of the high mode. The parameter \(\gamma_n>0\) is the learning rate. The term \(\widehat{\Delta}_{\boldsymbol{x}}\) is the batch estimate of the pooled high-minus-low payoff difference. The appendices shorten this estimator to \(\widehat{\Delta}_n\) The shared model averages sellers and updates log odds as shown in formula (16).
\begin{equation}
z_{n+1}=z_n+\gamma_n\widehat{\Delta}_{\boldsymbol{x}}(\theta_n)
\quad
\theta_n=\frac{e^{z_n}}{1+e^{z_n}},
\quad
\Delta_{\boldsymbol{x}}=\tfrac12(\Delta_1+\Delta_2)
\label{eq:update}
\end{equation}

The corresponding mean-field dynamics are \(\dot{\theta}=\theta(1-\theta)\Delta_{\boldsymbol{x}}(\theta)\) This equation gives the expected learning path after batch-level noise is averaged out. A positive pooled payoff difference raises \(\theta\), while a negative difference lowers it. A conditional-probability calculation (Appendix~\ref{app:proofs}) gives in formula (17).
\begin{equation}
\Delta_i(\theta;\boldsymbol{x})
=r-2+\frac{r a_jC}{m(1-a_im)},\qquad j\ne i
\label{eq:generaldrift}
\end{equation}

For \(k\in\{0,1,2\}\), let \(\bar\Delta_k\) denote the pooled mean drift when \(k\) interfaces are targeted. The appendices omit the bar for compactness. And as shown in formulas (18)-(20).
\begin{align}
\bar\Delta_0&=r-2+\frac{rC}{m(1-m)} \label{eq:d0}\\
\bar\Delta_1&=r-2+\frac{rC}{2m}
\left[\frac{1}{1-am}+\frac{a}{1-m}\right], \\
\bar\Delta_2&=r-2+\frac{raC}{m(1-am)} \label{eq:d2}
\end{align}

Equation~\eqref{eq:d0} is algebraically identical to the Cao--Hu no-buyer drift.The above formulas show an increase with the interest rate and a weighted combination of two market-participation ratios. The no-buyer drift as shown in formula (21).
\begin{equation}
\bar\Delta_0=2(r-1)-\frac{r\rho(1-\rho)}{m(1-m)}
\end{equation}

The no-buyer drift rate equals the positive contribution from the interest rate, minus the negative drag arising from the interaction between investor sentiment divergence and the proportion of buyers to sellers in the market.

\subsection{Methodological classification and solution concepts}
\label{sec:solution}

The model combines a normal-form payoff game with adaptive learning. Sellers do not directly choose \(\HH\) or \(\LL\); the shared model generates these prices. Equation~\eqref{eq:update} is a stochastic-approximation update, and its mean ordinary differential equation has the replicator form. This is not a classical repeated-game account of collusion because sellers use no trigger or punishment strategy. It is also not a Shapley stochastic game because sellers do not choose forward-looking policies that depend on the state. We fix the retraining rule and study the path of \(\theta\). Appendix~\ref{app:foundations} gives the formal comparison.

We use three solution concepts. Proposition~\ref{prop:target} gives the buyer's best response at each public state. Proposition~\ref{prop:defense} gives the provider--buyer Stackelberg outcome by backward induction. Propositions~\ref{prop:ordering} and \ref{prop:phase} characterize rest points and their local stability. The provider and buyer choices determine the quote probabilities; the fixed learning rule then determines which long-run states are stable.

\section{Targeting and Learning Dynamics}
\label{sec:results}

\subsection{Which interfaces does the buyer target?}

\begin{proposition} Buyer targeting.
\label{prop:target}
Away from the two equality cases, the buyer's unique optimal target count is
\[
k^*(\theta)=
\begin{cases}
2,&\chi<d\lambda(1-\lambda)A(\theta)\\
1,&d\lambda(1-\lambda)A(\theta)<\chi<d\lambda A(\theta)\\
0,&\chi>d\lambda A(\theta)
\end{cases}
\]

At equality, both adjacent choices are optimal. The value of \(k^*(\theta)\) is weakly increasing in \(\theta\).
\end{proposition}

\begin{figure}[t]
  \centering
  \includegraphics[width=\columnwidth]{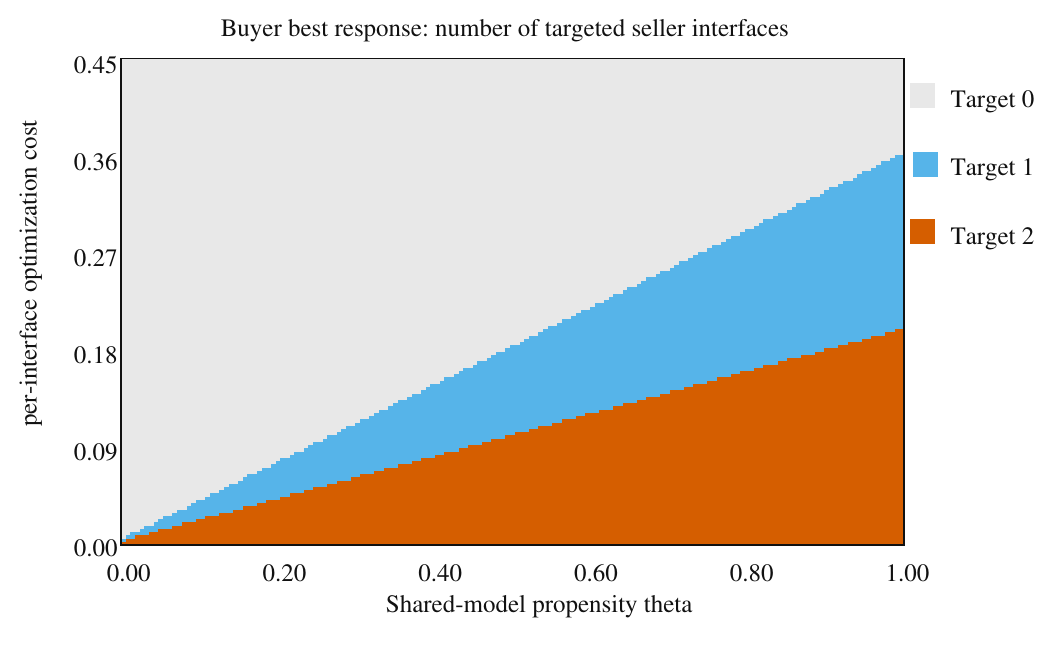}
  \Description{A heatmap with three regions. It shows when the buyer targets zero, one, or two seller interfaces as the high-price propensity and search cost change.}
  \caption{Buyer best response\ref{prop:target}.}
  \label{fig:targeting}
\end{figure}

The first target lowers the expected purchase price by \(d\lambda A\). The second target lowers it by only \(d\lambda(1-\lambda)A\). The second benefit is smaller because the first target may already remove the high--high event. Both benefits rise with \(A(\theta)\). This gives the monotonicity result. Figure~\ref{fig:targeting} shows the resulting three regions.

The target regions can also be written as state thresholds. Let \(u=1-\rho\) and \(v=2\rho-1\). When they lie in \([0,1]\), the first and second interfaces activate at as shown in formula (22).
\begin{equation}
\theta^{(1)}
=\frac{\chi/(d\lambda)-u^2}{v},
\qquad
\theta^{(2)}
=\frac{\chi/[d\lambda(1-\lambda)]-u^2}{v}
\label{eq:activation}
\end{equation}

Because \(\theta^{(2)}>\theta^{(1)}\), the buyer adds the first target before the second. A threshold below zero means that the corresponding target is used at every state; a threshold above one means that it is never used. The buyer may therefore target both interfaces when \(\theta\) is high and stop paying for the second target after \(\theta\) falls. The resulting learning drift is piecewise rather than fixed.

\subsection{How targeting changes learning}

\begin{proposition}[Drift ordering]
\label{prop:ordering}
For every interior state \(\theta\in(0,1)\), \(\rho>1/2\), and \(\lambda\in(0,1)\), and as shown in formula (23).
\begin{equation}
\bar\Delta_2(\theta)<\bar\Delta_1(\theta)<\bar\Delta_0(\theta).
\end{equation}
\end{proposition}

At \(\theta\in\{0,1\}\), all three drifts equal \(r-2<0\). Targeting changes not only the current price but also the correlation between seller outputs. This correlation can make a high output appear profitable after the learner conditions on that output. With \(K_0=rC/(2m)>0\), direct subtraction yields as shown in formulas (24)-(25).
\begin{align}
\bar\Delta_0-\bar\Delta_1
&=\frac{K_0(1-a)[1+m(1-a)]}
{(1-m)(1-am)}>0, \label{eq:gap01}\\
\bar\Delta_1-\bar\Delta_2
&=\frac{K_0(1-a)[1-m(1-a)]}
{(1-m)(1-am)}>0. \label{eq:gap02}
\end{align}

\begin{figure}[t]
  \centering
  \includegraphics[width=\columnwidth]{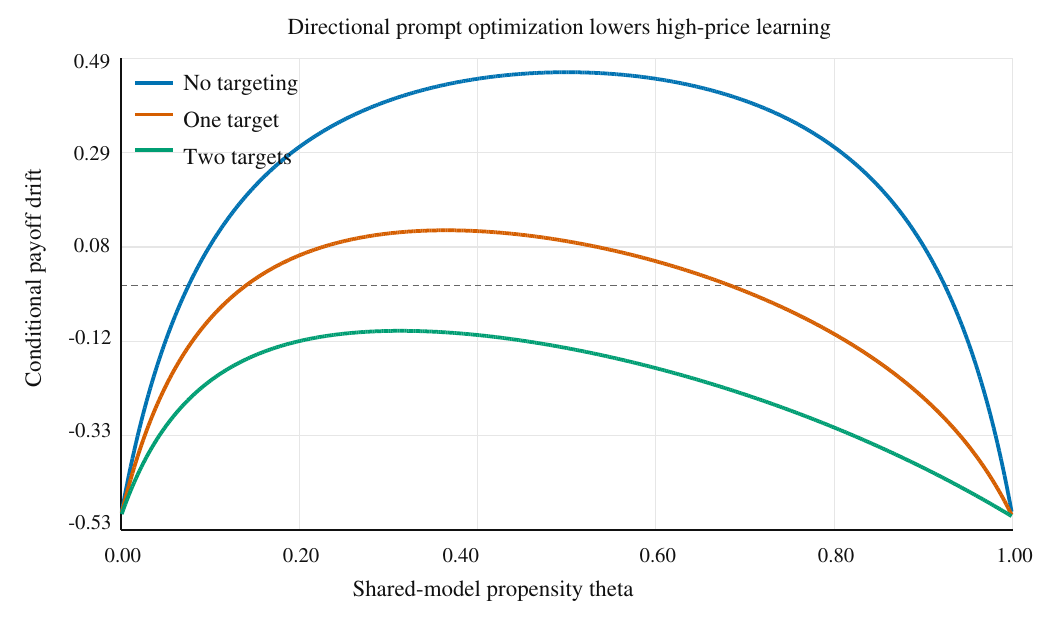}
  \Description{Three payoff-drift curves. The no-target curve is highest, the one-target curve is in the middle, and the two-target curve is lowest at every interior state.}
  \caption{Mean payoff drift for \(r=1.5\), \(\rho=0.9\), and \(\lambda=0.45\).}
  \label{fig:drift}
\end{figure}

Thus, each additional targeted interface strictly lowers the model's learning signal at every interior state. Figure~\ref{fig:drift} illustrates the ordering. The mechanism follows from the shared hidden mode. When seller \(i\) produces a high output, seller \(j\) is also more likely to have followed the high mode. This correlation can make \(\HH\) appear profitable in the pooled feedback. Targeting seller \(j\) multiplies its conditional high-price probability by \(a_j\). Targeting seller \(i\) also changes the payoff comparison for its low outputs. Both effects reduce the feedback advantage of \(\HH\), and Equations~\eqref{eq:gap01}--\eqref{eq:gap02} show that the ordering cannot reverse.By contrast, a buyer rebate applied after the quote and excluded from seller-profit feedback would not change learning in this way.

 Targeting lowers the probability of \(\HH\). With two targets, it also removes the positive-drift region.
 
\subsection{A demand-side phase transition}

The no-buyer benchmark has a positive-drift region only above. and the calculation formula is as shown in (26).
\begin{equation}
\rho_c(r)=\frac{1+\sqrt{(2-r)/r}}{2}.
\end{equation}

Thus, the positive-drift region is given by \(\rho>\rho_c(r)\), whilst \(\rho=\rho_c(r)\) represents the corresponding threshold. For \(0<r\leq2\), \(\rho_c(r)\) decreases monotonically with \(r\), indicating that a higher value of \(r\) is associated with a lower threshold for \(\rho\) to achieve positive drift. Hence, above equation establishes the parameter relationship that delineates the positive-drift region under the no-buyer benchmark. Suppose \(\rho>\rho_c(r)\) and define as follows.
\[
t=\frac{2-r}{r},\qquad
\beta=\frac{2(r-1)}{r},\qquad q=\rho(1-\rho).
\]

Under full targeting, Make the equation satisfy the formula (27).
\begin{equation}
\lambda_c(\rho,r)
=1-\frac{t}{1-2\sqrt{\beta q}} 
\label{eq:lambdac}
\end{equation}

\begin{proposition}[Demand-side phase transition]
\label{prop:phase}
Suppose \(\rho>\rho_c(r)\) and both seller interfaces are targeted. If \(\lambda>\lambda_c(\rho,r)\), then \(\bar\Delta_2(\theta)<0\) at every interior state and every mean-field trajectory converges to \(\theta=0\). At equality, the drift is nonpositive and touches zero at one interior state. If \(\lambda<\lambda_c(\rho,r)\), the drift is positive on a nonempty interval. Then both \(\theta=0\) and an interior high-price equilibrium are locally attracting.
\end{proposition}

To see the threshold, write \(m=(1-\rho)+(2\rho-1)\theta\). Then \(C=(m-1+\rho)(\rho-m)\), and \(\bar\Delta_2>0\) is equivalent to positivity of the concave quadratic, and as shown in formula (28).
\begin{equation}
-a\beta m^2+(a-t)m-aq 
\end{equation}

Its discriminant is zero exactly at \(a=1-\lambda_c\). Prompt optimization therefore does more than lower the current price. Once efficacy passes the critical value, there is no interior state at which learning moves toward higher prices. For \(r=1.5\) and \(\rho=0.9\), this threshold is \(\lambda_c=0.3465\). Below it, the drift has two interior roots. The lower root \(\theta_-\) is the boundary between the two basins. An initial state below it moves toward zero, while an initial state above it moves toward the stable point \(\theta_+\). At \(\lambda=\lambda_c\), the two roots meet at one semistable rest point. For \(\lambda>\lambda_c\), both roots disappear in a saddle-node bifurcation, so the high-price basin is removed. This is a long-run change in learning, not only a one-period price cut.

\begin{corollary}[Resistance of a high-fidelity monoculture]
\label{cor:fidelity}
For fixed \(r\), \(\lambda_c(\rho,r)\) is increasing on
\((\rho_c(r),1]\), with
\[
\lambda_c(\rho_c(r),r)=0,
\qquad
\lim_{\rho\to1}\lambda_c(\rho,r)=\frac{2(r-1)}{r}.
\]
\end{corollary}

A system just above the no-buyer phase boundary is fragile. Any positive full-target intervention removes its positive-drift interval. A high-fidelity shared model is harder to move away from high prices because each high output reveals the common mode more accurately.

\begin{corollary}[A sufficient condition under endogenous targeting]
\label{cor:endogenous}
Suppose \(\rho>\rho_c(r)\), \(\lambda>\lambda_c(\rho,r)\), and as shown in formula (29).
\begin{equation}
\chi<d\lambda(1-\lambda)(1-\rho)^2    
\end{equation}

Then the buyer targets both interfaces at every state and every mean-field trajectory converges to \(\theta=0\).
\end{corollary}

The condition is sufficient, not necessary. It follows from \(A(\theta)\ge(1-\rho)^2\); when it fails, \(k^*(\theta)\) may change along the path. Appendix Figure~\ref{fig:phase} gives the efficacy--cost map.

\subsection{Breadth and depth of prompt optimization}
\label{sec:breadth-depth}

The main model assumes that a successful prompt moves a quote all the way from \(\HH\) to \(\LL\). We now allow a partial price reduction. Both interfaces are targeted, so \(k=2\), and search cost is held fixed. The parameter \(\lambda\) measures the \emph{breadth} of the capability: the probability that an optimized prompt reduces a would-be high quote. Conditional on success, \(\delta\in[0,1]\) measures its \emph{depth}: the share of the high--low markup that is removed. We write the resulting intermediate quote as \(\HH_\delta\), and the price as shown in formula (30).
\begin{equation}
p(\HH_\delta)=p_H-\delta(p_H-p_L)
\end{equation}

Thus, \(\delta=1\) recovers the main model, whereas \(\delta=0\) corresponds to no price reduction. Breadth refers to the extent of prompt intervention rather than the number of targeted interfaces, which remains fixed at \(k\). Let \(Y_i\in[0,1]\) denote seller \(i\)'s normalized final quote, with \(Y_i=0\) corresponding to \(\LL\) and \(Y_i=1\) corresponding to \(\HH\), and let \(y_i\) denote a realization of \(Y_i\). We extend the stage payoff from the four endpoint outcomes to intermediate quotes as (31).
\begin{equation}
\pi_i(y_i,y_j)=2+(r-2)y_i+ry_j.
\end{equation}

Thus, the realized payoff in the learning score is \(\Pi_i=\pi_i(Y_i,Y_j)\). \textbf{Assumption 3 (fractional endpoint credit for intermediate quotes).} The learner must assign a score to an intermediate quote. We use a linear rule: an \(\HH_\delta\) output receives weight \(1-\delta\) on the high endpoint and weight \(\delta\) on the low endpoint. This rule extends the two-action score in \eqref{eq:ipw}; it is not implied by the Cao--Hu benchmark. Appendix~\ref{app:proofs} gives the exact score. The next result depends on this rule; keeping the original raw \(\HH\) label after a partial reduction would give a different drift.

\begin{proposition}[Breadth--depth separation]
\label{prop:breadth-depth}
Assume full targeting, independent conversions as in Assumption~1, the bilinear payoff extension above, and fractional endpoint credit. Define \(\eta=\lambda\delta\), and suppose \(\rho>\rho_c(r)\). The mean learning drift as (32).
\begin{equation}
\Delta_{BD}(\theta;\lambda,\delta)
=r-2+\frac{r(1-\eta)C}
{m[1-(1-\eta)m]}
=\bar\Delta_2(\theta;\eta)
\label{eq:bd-drift}
\end{equation}

Hence the deterministic mean path, rest points, and stability depend on breadth and depth only through \(\eta\). Every mean-field path starting at \(\theta\in(0,1)\) converges to zero if and only if \(\lambda\delta>\lambda_c(\rho,r)\). At equality, one interior semistable rest point remains. However, the buyer's current expected payment as shown in formula (33).
\begin{equation}
\bar p_B(\theta;\lambda,\delta)
=p_L+dA(\theta)\bigl[1-\delta(2\lambda-\lambda^2)\bigr]
\label{eq:bd-payment}
\end{equation}

For a fixed \(\eta>0\), this payment is strictly increasing in \(\lambda\) over feasible decompositions. Thus, a narrower but deeper capability gives the same mean learning path and a lower current payment than a broader but shallower capability with the same \(\eta\).
\end{proposition}

The difference comes from the buyer's minimum-price rule. When both baseline quotes are high, one deep reduction is enough to create a much lower binding quote. By contrast, the seller model averages the fractional credit assigned to all realized quotes. Its mean learning drift therefore depends only on \(\lambda\delta\), although finite-batch variances may differ. This separates the buyer's current payment from the model's long-run learning.

\begin{table}[b]
\caption{Four breadth--depth combinations}
\label{tab:breadth-depth}
\centering
\footnotesize 
\begin{tabular*}{\columnwidth}{@{\extracolsep{\fill}}lccccc@{}}
\toprule
Case & \(\lambda\) & \(\delta\) & \(\eta\) & \(\bar p_B\) & \(\theta_\infty\)\\
\midrule
A: broad--deep & 0.800 & 0.800 & 0.640 & 1.114 & 0.000\\
B: broad--shallow & 0.800 & 0.200 & 0.160 & 1.396 & 0.770\\
C: narrow--deep & 0.200 & 0.800 & 0.160 & 1.349 & 0.770\\
D: narrow--shallow & 0.200 & 0.200 & 0.040 & 1.455 & 0.891\\
\bottomrule
\end{tabular*}
\end{table}

\begin{figure*}[t]
  \centering
  \includegraphics[width=\textwidth]{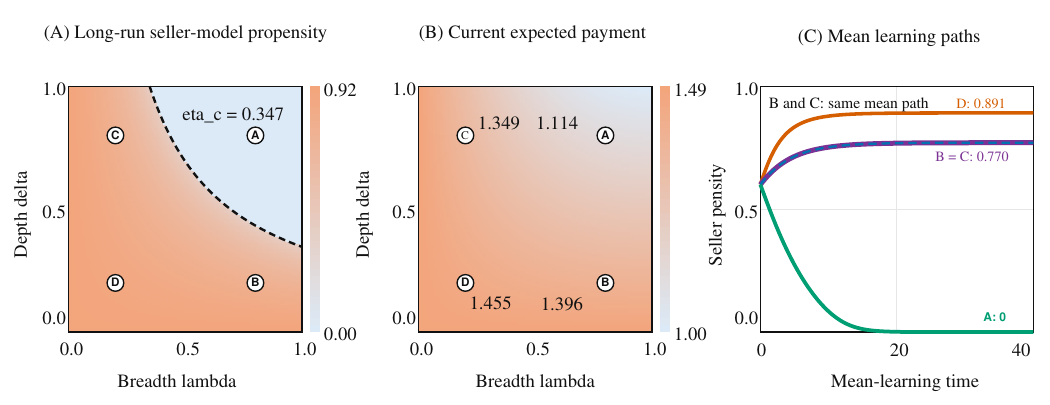}
  \vspace{-3pt}
  \Description{Two heatmaps and one learning-path plot compare prompt breadth and depth. The two mixed cases have the same learning path but different current payments.}
  \vspace{-3pt}
  \caption{Breadth--depth effects with two targeted interfaces}
  \label{fig:breadth-depth}
\end{figure*}

In the figure 4, (A) Terminal seller-model propensity from \(\theta_0=0.6\); the dashed curve is \(\lambda\delta=\lambda_c=0.3465\). (B) Current expected payment, excluding the common search cost. (C) Mean learning paths for the four cases in Table~\ref{tab:breadth-depth}. Cases B and C overlap because both have \(\eta=0.16\), but C has a lower current payment. Values at a degenerate endpoint are shown by continuous limits.

\subsection{Provider defense}
\label{sec:defense}

Before the buyer acts, the shared-model provider chooses \(g\in\{0,1\}\). If \(g=1\), the provider activates prompt normalization, which removes directional steering by setting \(\lambda=0\), at a cost \(K>0\). If \(g=0\), no defense is applied, and the buyer chooses \(k^*(\theta)\) under the original efficacy \(\lambda\). We measure the provider's gross value by the average profit of the sellers. This objective is appropriate when the provider is vertically integrated with the sellers or when its revenue is contractually linked to seller profits; without such a link, the provider has no direct economic incentive to incur the defense cost. For target multipliers \((a_1,a_2)\), the provider's expected gross value as shown in formula (34).
\begin{equation}
V(a_1,a_2)=2+(r-1)(a_1+a_2)m.
\end{equation}

With \(k\) targeted interfaces, each receiving multiplier \(1-\lambda\), this becomes as formula (35).
\begin{equation}
V_k=2+(r-1)m(2-k\lambda).
\end{equation}

\begin{proposition}[Stackelberg defense]
\label{prop:defense}
Let \(k^*(\theta)\) be the buyer's no-defense best response. By backward induction, the provider deploys the guardrail in the subgame-perfect outcome exactly. And as shown in formula (36).
\begin{equation}
K<(r-1)m(\theta)\lambda k^*(\theta).
\end{equation}

It is indifferent at equality. If \(k^*(\theta)=0\), any strictly costly defense is rejected. We use \(r=1.5\), \(\rho=0.9\), \(\theta_0=0.6\), \(p_L=1\), and \(p_H=2\). Payment is evaluated at \(\theta_0\) and excludes the common \(2\chi\) search cost. Here, \(\theta_\infty\) is the terminal mean-field propensity.The threshold compares the seller-profit gain from blocking buyer search with the guardrail cost. A costly defense is never used when the buyer targets no interface. Appendix~\ref{app:robustness} gives the numerical pattern, private-benefit comparison, and a continuous-defense extension.
\end{proposition}

\section{Validation, Discussion, and Limitations}
\label{sec:discussion}

\subsection{Numerical validation and robustness}
\label{sec:numerics}

All numerical results are generated by a lightweight Python implementation of the analytical model, with no LLM calls or fine-tuning. We evaluate the buyer-targeting rule on a dense parameter grid and verify the predicted drift ordering, with all results matching the analytical expressions to machine precision. Figures~\ref{fig:targeting} and~\ref{fig:drift} show the target choice and its effect on learning, while Figure~\ref{fig:breadth-depth} shows that the two mixed breadth--depth strategies share the same deterministic mean path but differ in current payments. Appendix Figures~\ref{fig:defense} and~\ref{fig:phase} report the defense threshold and efficacy--cost phase map. The accompanying code reproduces all figures and CSV outputs with a single command.

Our baseline assumes prompt optimization against the seller's model. To assess model mismatch, suppose the buyer instead searches a surrogate model, and let \(\tau\in[0,1]\) denote the probability that a successful prompt transfers its directional effect to the seller model. The effective efficacy is then \(\tau\lambda\), so the analytical results depend on this product.

\begin{corollary}[Minimum Surrogate Transfer]
\label{cor:transfer}
Under full targeting, surrogate-optimized prompts eliminate the positive-drift region if and only if \(\tau\lambda>\lambda_c(\rho,r)\). When \(\lambda_c/\lambda\le 1\), the minimum required transferability as shown in formula (37).
\begin{equation}
\tau_c=\frac{\lambda_c}{\lambda}.
\end{equation}

Otherwise, no feasible \(\tau\in[0,1]\) can eliminate the high-price phase at the given nominal efficacy \(\lambda\).
\end{corollary}

The result shows that higher output fidelity requires greater transferability for surrogate-based prompt optimization to have the same qualitative effect. Appendix~\ref{app:robustness} provides the derivation and corresponding threshold figure. The threshold is analytical; in deployment, however, prompt-transfer performance may deteriorate as the model or environment changes~\cite{zhou2025scale}.

\subsection{Counter-agency}
\label{sec:counter-agency}

The analysis shows how buyer-side AI can counter seller-side pricing power. Because sellers share a hidden model state, their high quotes are correlated and can appear more profitable in pooled feedback, reinforcing the high-price state. The buyer intervenes only through prompt wording, weakening this feedback advantage without changing seller payoffs or model weights. When sufficiently strong, the intervention eliminates the stable high-price state.

The provider therefore faces a trade-off between suppressing buyer-side steering and incurring defense costs. Under the objective in Section~\ref{sec:model}, prompt normalization is adopted only when the resulting gain in seller profit exceeds its cost. Thus, prompt-level interventions can affect not only transaction-level prices but also the learning dynamics of the shared model.

\subsection{Implications for agent-market design}
\label{sec:implications}

First, market structure depends not only on who sets prices but also on who can interact strategically with the underlying models. A market may appear decentralized while seller agents remain coupled through a shared model state. Buyers that can optimize prompts are therefore active participants even without post-quote bargaining. Agent-market evaluations should report whether each side can probe models, adapt prompts, and commit to messages, as these capabilities can affect long-run dynamics.

Second, the value of defensive mechanisms is state-dependent. Prompt normalization matters when buyer-side search is effective; when \(\theta\) is low, both search and defense may yield limited gains. State-dependent normalization or query fees could reduce unnecessary intervention, but may also preserve higher seller prices, creating different incentives for buyers, sellers, and providers.

Third, price observations alone cannot identify prompt-induced effects. Controlled evaluations should hold product and transaction facts fixed while varying only prompt wording, allowing changes in output probabilities to be measured directly. This separates prompt effects from transaction characteristics and avoids inferring coordination from price levels alone.

\subsection{Risk, scope and limitations}
\label{sec:limitations}

Our analysis uses only verified facts and an approved offline model copy, excluding deception, prompt injection, access-control evasion, and interference with live training. However, asymmetric access to model copies or search budgets may advantage larger buyers, while aggressive prompt normalization may suppress legitimate personalization. Future evaluations should therefore report search budgets, failed prompt transfers, and distributional effects across market participants.

Our conclusions rely on three assumptions. First, directional steerability is not calibrated on a real pricing model; if the model is invariant to the considered prompt transformations, then \(\lambda=0\) and prompt search has no effect on either prices or learning dynamics. Second, the long-run result depends on Cao and Hu's pooled, payoff-monotone update rule; alternative learning rules may yield different drift dynamics. Third, the breadth--depth equivalence requires fractional endpoint credit, bilinear payoff interpolation, and independent conversion events, and need not hold for raw-label outcomes. Thus, our results establish a mechanism under the stated assumptions rather than evidence that prompt-induced pricing effects are widespread in deployed systems. They also make no legal determination about whether any particular implementation constitutes collusion.

\section{Conclusion}

We studied how autonomous buyer agents can influence market dynamics when seller agents share a common foundation model. Our analysis shows that buyer-side prompting is not merely a local price-optimization mechanism: by changing seller actions and the resulting learning feedback, it can reshape the long-run behavior of the shared model.

We established state-dependent targeting thresholds, characterized a phase transition in which sufficiently strong buyer intervention drives the system toward the low-price state, and showed that breadth--depth prompt strategies with the same effective intervention can produce learning dynamics while differing in immediate procurement cost. We also analyzed provider-side prompt normalization as a strategic defense against such interventions.

These results highlight a broader multi-agent systems phenomenon: when agents interact through a shared learned model, local optimization can propagate into system-level learning dynamics. Future work will extend the framework to heterogeneous models, richer action spaces, and empirical multi-agent systems with realistic learning and feedback mechanisms.

\bibliographystyle{ACM-Reference-Format}
\bibliography{references}

\clearpage
\appendix

\section{Notations}
The core notation is summarized in Table~\ref{tab:notation}.
\begin{table*}[t]
\caption{Core notation. Local algebraic abbreviations are defined where they are used.}
\label{tab:notation}
\scriptsize
\centering
\setlength{\tabcolsep}{3.5pt}
\renewcommand{\arraystretch}{1.08}
\begin{tabularx}{\textwidth}{@{}lXlX@{}}
\toprule
Symbol & Meaning \\
\midrule
\(i,j\in\{1,2\}\) & Seller indices, with \(j\ne i\) when comparing the two sellers. \\
\(\HH,\LL;\ S_i\) & High and low pricing outputs; seller \(i\)'s output (after targeting when intervention is present). \\
\(r\in(1,2)\) & Stage-payoff parameter governing the relative profitability of high pricing. \\
\(M\in\{\HH,\LL\}\) & Shared latent pricing mode drawn for a pricing round. \\
\(\theta;\ \theta_0,\theta_n,\theta_\infty\) & Probability of the high latent mode; its initial, round-\(n\), and terminal mean-field values. \\
\(\rho;\ \rho_c(r)\) & Output fidelity, \(\Prb(S_i=M\mid M)\) before targeting; critical fidelity above which the no-buyer drift is positive on an interval. \\
\(m(\theta)\) & Baseline probability that one seller produces a high quote. \\
\(A(\theta)\) & Baseline probability that both sellers produce high quotes. \\
\(C(\theta)\) & Covariance of baseline high-output indicators, \(C=A-m^2\). \\
\(x_i;\ \boldsymbol{x}=(x_1,x_2)\) & Indicator that seller interface \(i\) is targeted; the targeting vector. \\
\(k;\ k^*(\theta)\) & Number of targeted interfaces, \(k=x_1+x_2\); the buyer's optimal target count at state \(\theta\). \\
\(\lambda\) & Probability that targeting converts a would-be high quote to a low quote; breadth of success in the partial-reduction extension. \\
\(a_i,a\) & High-output survival multipliers \(a_i=1-\lambda x_i\) and \(a=1-\lambda\). \\
\(p_L,p_H;\ d\) & Low and high binding prices; the price gap \(d=p_H-p_L>0\). \\
\(\chi;\ J_B(k;\theta)\) & Search cost per targeted interface; expected buyer cost including procurement payment and search costs. \\
\(\xi;\ \mathcal{Q}(\xi),\varphi\) & Verified transaction facts; the set of prompts expressing those facts and a candidate prompt in that set. \\
\(\Pi_i;\ h_i\) & Seller \(i\)'s realized stage payoff; its high-output probability after targeting, \(h_i=a_im\). \\
\(D_i;\ \Delta_i\) & Inverse-probability-weighted learning score; its mean, the seller's conditional high-minus-low payoff difference. \\
\(\Delta_{\boldsymbol{x}};\ \widehat{\Delta}_{\boldsymbol{x}}\) & Pooled conditional payoff difference, \((\Delta_1+\Delta_2)/2\); its batch estimate (also written \(\widehat{\Delta}_n\) in the appendices). \\
\(n;\ z_n,\gamma_n\) & Retraining-round index; log odds \(z_n=\log[\theta_n/(1-\theta_n)]\) and positive learning rate. \\
\(\bar\Delta_k(\theta)\) & Pooled mean payoff difference with \(k\) targets, also written \(\Delta_k\) in the appendices; the state drift is \(\theta(1-\theta)\bar\Delta_k(\theta)\). \\
\(u,v\) & Algebraic abbreviations \(u=1-\rho\) and \(v=2\rho-1\). \\
\(\theta^{(1)},\theta^{(2)}\) & State thresholds at which the first and second seller interfaces become worth targeting. \\
\(K_0\) & Positive interior-state factor \(rC/(2m)\) used to compare the three mean payoff differences. \\
\(f_a(m)\) & Concave quadratic in Equation~\eqref{eq:phase-quadratic} whose positivity characterizes positive full-target drift. \\
\(t,\beta,q\) & Algebraic abbreviations \(t=(2-r)/r\), \(\beta=2(r-1)/r\), and \(q=\rho(1-\rho)\). \\
\(\lambda_c(\rho,r)\) & Critical full-target efficacy; for \(\rho_c<\rho<1\), all interior paths converge to zero when \(\lambda>\lambda_c\). \\
\(\theta_-,\theta_+\) & Lower unstable and upper stable interior rest points when the mean dynamics are bistable. \\
\(\delta;\ \HH_\delta\) & Conditional depth of a successful price reduction; the intermediate quote priced at \(p_H-\delta d\). \\
\(Y_i;\ y_i\) & Seller \(i\)'s normalized final quote in \([0,1]\); a realized value, with zero denoting \(\LL\) and one denoting \(\HH\). \\
\(\pi_i(y_i,y_j)\) & Seller \(i\)'s stage-payoff extension to intermediate quotes; \(\Pi_i=\pi_i(Y_i,Y_j)\). \\
\(R_H(y),R_L(y)\) & High- and low-endpoint payoffs against rival quote intensity \(y\). \\
\(\eta;\ \Delta_{BD}\) & Effective breadth--depth capability \(\eta=\lambda\delta\); pooled mean payoff difference under fractional endpoint credit. \\
\(\bar p_B(\theta;\lambda,\delta)\) & Buyer's expected procurement payment in the breadth--depth extension, excluding search cost. \\
\(g\in\{0,1\};\ K\) & Provider's binary prompt-normalization decision; cost of deploying normalization. \\
\(V(a_1,a_2);\ V_k\) & Provider's expected gross value, measured by average seller profit; this value with \(k\) targets. \\
\(\tau;\ \tau_c\) & Probability that successful surrogate optimization transfers to the deployed model; threshold ratio \(\tau_c=\lambda_c/\lambda\). \\
\(\E,\Prb,\ind\{\cdot\}\) & Expectation, probability, and an indicator equal to one when its stated condition holds. \\
\bottomrule
\end{tabularx}
\end{table*}

\section{Game-Theoretic Positioning}
\label{app:foundations}

This appendix places the model within standard game-theoretic categories. The shortest accurate description is an \emph{adaptive multi-agent pricing model with a finite payoff game, stochastic approximation, and replicator-style mean dynamics}. It contains repeated interaction and a changing state, but it is neither a standard repeated-game collusion model nor a standard stochastic game.

\subsection{One-shot prisoner's dilemma}

A two-player normal-form game specifies action sets and one-period payoffs. The classical Prisoner's Dilemma can be written.
\[
\begin{array}{c|cc}
 & C & D\\ \hline
C &(R,R)&(S,T)\\
D &(T,S)&(P,P)
\end{array},
\qquad T>R>P>S.
\]

Action \(D\) strictly dominates \(C\), so \((D,D)\) is the unique Nash equilibrium. However, both players prefer \((C,C)\) because \(R>P\). Above equation has exactly this ordinal structure, and as follow.
\[
C\leftrightarrow\HH,\qquad D\leftrightarrow\LL,\qquad
(T,R,P,S)=(2+r,2r,2,r).
\]

For \(1<r<2\), we have \(2+r>2r>2>r\). Thus, \(\LL\) is the unique one-shot best response to either seller action, while both sellers prefer the joint high-price outcome. This payoff game is the static foundation of the paper. It supplies payoffs, but it does not explain why \(\HH\) remains in use.

\subsection{Beyond repeated-game collusion}

In an infinitely repeated game, seller \(i\) chooses a history-dependent strategy \(\sigma_i:h_t\mapsto\Delta(\{\HH,\LL\})\) and evaluates a discounted payoff as shown in formula (38).

\begin{equation}
(1-\omega)\sum_{t=0}^{\infty}\omega^t
u_i(S_{1t},S_{2t})
\end{equation}

In a classical repeated game, high prices can be sustained by intertemporal incentives: a seller cooperates today because deviation may trigger future punishment, with the discount factor and punishment path determining equilibrium incentives.

Our sellers do not choose history-contingent strategies, condition on public histories, or optimize discounted continuation values. They simply respond to a shared model whose outputs evolve through pooled feedback. Following Cao and Hu~\cite{cao2026monoculture}, the high-price rest point is therefore a product of shared-model learning rather than a repeated-game equilibrium sustained by punishment. Although the interaction unfolds repeatedly over time, its underlying mechanism is not classical repeated-game collusion.

\subsection{Relation to a stochastic game}

A standard stochastic game has a public state \(s_t\), strategic actions \(a_t\), stage payoffs \(u_i(s_t,a_t)\), and a transition kernel as shown in formula (39).
\begin{equation}
Q(s_{t+1}\mid s_t,a_t)
\end{equation}

In stochastic games, players optimize state-contingent policies because actions affect both current payoffs and future states~\cite{shapley1953stochastic}. Our model instead treats the learning rule as given: sellers do not condition on \(\theta_t\) or optimize continuation values. The buyer and provider strategically choose the output kernel, while the resulting state evolution forms a stochastic-learning layer rather than a forward-looking stochastic-game equilibrium.

\subsection{Evolutionary and stochastic-approximation}

For a population state \(x\), the classical replicator as shown in formula (40). 
\begin{equation}
\dot{x}_a=x_a\bigl(u_a(x)-\bar u(x)\bigr)
\end{equation}

With two actions, writing \(x\) for the share of action \(\HH\) gives as shown in formula (41).
\begin{equation}  
\dot{x}=x(1-x)\bigl(u_{\HH}(x)-u_{\LL}(x)\bigr)
\end{equation}

The better-performing action gains weight; rest points and their stability replace a single static best-response calculation. Cao and Hu use the payoff-based log-odds update shown in \eqref{eq:update} \cite{cao2026monoculture}. That exact update is the stochastic-approximation recursion. After transforming from log odds to \(\theta\), its first-order expansion as shown in formula (42).
\begin{equation}
\theta_{n+1}
=\theta_n+\gamma_n\theta_n(1-\theta_n)\widehat{\Delta}_n
+O(\gamma_n^2)
\end{equation}

When the feedback estimator is replaced by its conditional mean, the limiting dynamics as shown in formula (43).
\begin{equation}
\dot{\theta}
=\theta(1-\theta)\Delta_{\boldsymbol{x}}(\theta)
\end{equation}

which has the two-action replicator form. Here, \(\theta\) is a model propensity rather than a biological population share. We therefore use the term \emph{replicator-style learning dynamics}, not a literal population-evolution model. The phrase \emph{mean-field dynamics} refers to the expected drift of the learning recursion; it does not refer to a mean-field game.

\subsection{The complete method stack}

The paper uses four nested analytical objects. First, the Prisoner's-Dilemma-like payoff environment supplies seller payoffs. Second, the shared latent mode and fidelity parameter define a correlated stochastic output kernel. Third, the buyer chooses its target set, and the provider extension adds a Stackelberg defense choice. Fourth, pooled payoff feedback updates \(\theta\). We solve the buyer's static best response and the provider's subgame-perfect defense, derive the intervention-specific drift \(\Delta_{\boldsymbol{x}}\), and then study fixed points, local stability, and phase transitions. The buyer does not create a separate three-player pricing Nash equilibrium. It changes the stochastic kernel that feeds the shared learner.

\section{Complete Proofs}
\label{app:proofs}

\subsection{Preliminaries}

For compactness, let \(u=1-\rho\), \(v=2\rho-1\), \(m=u+v\theta\), and \(A=u^2+v\theta\). The shared-mode covariance as shown in formula (44).
\begin{equation}
C=A-m^2=\theta(1-\theta)v^2
\end{equation}

Under target vector \(\boldsymbol{x}\), seller \(i\)'s high-output marginal is \(a_im\), and the joint high-output probability is \(a_1a_2A\). For \(j\ne i\),
\begin{align*}
\Prb(S_j=\HH\mid S_i=\HH)
&=\frac{a_ia_jA}{a_im}=\frac{a_jA}{m},\\
\Prb(S_j=\HH\mid S_i=\LL)
&=\frac{a_jm-a_ia_jA}{1-a_im}
=\frac{a_j(m-a_iA)}{1-a_im}.
\end{align*}

The stage game gives\[\E[\Pi_i\mid S_i=\HH]=r+r\Prb(S_j=\HH\mid S_i=\HH),\]and\[\E[\Pi_i\mid S_i=\LL]=2+r\Prb(S_j=\HH\mid S_i=\LL).\]

Subtracting and simplifying.
\begin{align*}
\Delta_i
&=r-2+ra_j\left[
\frac{A}{m}-\frac{m-a_iA}{1-a_im}
\right]\\
&=r-2+\frac{ra_j(A-m^2)}{m(1-a_im)}
=r-2+\frac{ra_jC}{m(1-a_im)},
\end{align*}

which proves \eqref{eq:generaldrift} and yields \eqref{eq:d0}--\eqref{eq:d2}.

\subsection{Proof of lemma~\ref{lem:signature}}

\[
\operatorname{Cov}(\ind\{S_1=\HH\},\ind\{S_2=\HH\})
=a_1a_2A-(a_1m)(a_2m)=a_1a_2C.
\] If exactly one interface is targeted, one multiplier is \(a<1\) and the other is one, so the high-output marginals are \(am\) and \(m\).

\subsection{Proof of proposition~\ref{prop:target}}

From \eqref{eq:buyercost}, the gain from the first target is
\[
J_B(0)-J_B(1)=d(1-a)A-\chi=d\lambda A-\chi.
\]

The incremental gain from the second target is
\[
J_B(1)-J_B(2)=d(a-a^2)A-\chi
=d\lambda(1-\lambda)A-\chi.
\]

Because \(0<1-\lambda<1\), the second marginal benefit is strictly smaller than the first.
Comparing each with zero gives the three regions and equality ties. Finally \(A'(\theta)=2\rho-1>0\), so both marginal benefits rise with \(\theta\), and \(k^*\) is weakly increasing.

\subsection{Proof of proposition~\ref{prop:ordering}}

At an interior state \(C>0\), \(K_0=rC/(2m)>0\). Using \eqref{eq:d0}--\eqref{eq:d2},
\begin{align*}
\Delta_0-\Delta_1
&=K_0\left[\frac{2-a}{1-m}-\frac{1}{1-am}\right]\\
&=\frac{K_0(1-a)[1+m(1-a)]}
{(1-m)(1-am)}>0,
\end{align*}
and
\begin{align*}
\Delta_1-\Delta_2
&=K_0\left[\frac{1-2a}{1-am}+\frac{a}{1-m}\right]\\
&=\frac{K_0(1-a)[1-m(1-a)]}
{(1-m)(1-am)}>0.
\end{align*}

All denominator terms are positive because \(m\in(0,1)\) and \(a\in(0,1)\).
At \(\theta\in\{0,1\}\), \(C=0\), so all three drifts reduce to \(r-2\).

\subsection{Proof of Proposition~\ref{prop:phase}}

Let \(m=u+v\theta\), so \(m\in[u,\rho]\), It is obvious that the conclusion of formula (45) can be obtained.
\begin{equation}
C=(m-u)(\rho-m).
\end{equation}

Under full targeting, \(\Delta_2>0\), It is obvious that the conclusion of formula (46) can be obtained.
\begin{equation}
\frac{a(m-u)(\rho-m)}{m(1-am)}>t .
\end{equation}

Using \(u\rho=q\) and collecting terms, this condition becomes as (47).
\begin{equation}
f_a(m)\equiv-a\beta m^2+(a-t)m-aq>0.
\label{eq:phase-quadratic}
\end{equation}

The quadratic is strictly concave and has discriminant as shown in formula (48).
\begin{equation}
\mathcal{D}(a)=(a-t)^2-4a^2\beta q.
\end{equation}

In the high-fidelity regime \(\rho>\rho_c(r)\), \(f_a\) is positive on a nonempty feasible interval iff as shown ins formula (49).
\begin{equation}
a-t>2a\sqrt{\beta q},
\end{equation}

or equivalently as shown in formula (50).
\begin{equation}
a>a_c(\rho,r)\equiv
\frac{t}{1-2\sqrt{\beta q}}.
\end{equation}

If \(a<a_c\), \eqref{eq:phase-quadratic} is negative throughout the interior, so
\(\dot{\theta}<0\) and every trajectory converges monotonically to zero.
If \(a=a_c\), the discriminant is zero and \(f_a\) has one interior tangency.
If \(a>a_c\), the two roots are as follow.
\[
m_{\pm}=
\frac{(a-t)\pm\sqrt{\mathcal{D}(a)}}{2a\beta},
\qquad
\theta_{\pm}=
\frac{m_{\pm}-(1-\rho)}{2\rho-1}.
\]

The drift is negative below \(\theta_-\), positive on \((\theta_-,\theta_+)\), and negative above \(\theta_+\). Hence \(\theta_-\) is unstable, whereas \(0\) and \(\theta_+\) are locally attracting. Substituting \(a=1-\lambda\) gives \eqref{eq:lambdac} and all three cases.

\subsection{Proof of Proposition~\ref{prop:breadth-depth}}

Let \(X_i\in\{0,1\}\) be the baseline low--high output and let \(B_i\sim\operatorname{Bernoulli}(\lambda)\) record prompt success. Conditional on \((M,X_1,X_2)\), the two success draws remain independent Bernoulli variables with parameter \(\lambda\). The final quote intensity as shown in formula (51).
\begin{equation}
Y_i=X_i(1-\delta B_i).
\end{equation}

Write \(\eta=\lambda\delta\) and \(\alpha=1-\eta\).
Then

\[
\E[Y_i]=\alpha m,
\qquad
\E[Y_iY_j]=\alpha^2A.
\]

The endpoint payoffs against intensity \(y\) are
\[
R_H(y)=r(1+y),
\qquad
R_L(y)=2+ry.
\]

They satisfy
\(\pi_i(y_i,y_j)=y_iR_H(y_j)+(1-y_i)R_L(y_j)\).
Fractional endpoint credit therefore uses the score as shown in formula (52).
\begin{equation}
D_i^{BD}
=\frac{Y_iR_H(Y_j)}{\alpha m}
-\frac{(1-Y_i)R_L(Y_j)}{1-\alpha m}.
\label{eq:bd-score}
\end{equation}

The expected high-endpoint term is
\(r+r\alpha A/m\).
The expected low-endpoint term is
\(2+r\alpha(m-\alpha A)/(1-\alpha m)\).
Their difference is
\[
r-2+r\alpha\left[
\frac{A}{m}-\frac{m-\alpha A}{1-\alpha m}
\right]
=r-2+\frac{r\alpha C}{m(1-\alpha m)},
\]

which proves \eqref{eq:bd-drift}. Proposition~\ref{prop:phase} then applies with effective efficacy \(\eta\). For the payment result, a reduction occurs only when both baseline quotes are high and at least one of the two prompt attempts succeeds.The latter event has probability \(1-(1-\lambda)^2=2\lambda-\lambda^2\). This gives \eqref{eq:bd-payment}. Holding \(\eta\) fixed and substituting \(\delta=\eta/\lambda\) gives as shown in formula (53).
\begin{equation}
\bar p_B=p_L+dA(\theta)[1-2\eta+\eta\lambda].
\end{equation}

Its derivative with respect to \(\lambda\) is \(dA(\theta)\eta>0\).

\subsection{Proofs of corollaries~\ref{cor:fidelity} and~\ref{cor:endogenous}}

For Corollary~\ref{cor:fidelity}, let
\[
D(\rho)=1-2\sqrt{\beta\rho(1-\rho)}.
\]

On \(\rho>1/2\), \(\rho(1-\rho)\) is strictly decreasing, so \(D(\rho)\) is strictly increasing.Because \(a_c=t/D(\rho)\), \(a_c\) decreases and \(\lambda_c=1-a_c\) increases.
Substitution of \(\rho_c(r)\) gives \(a_c=1\), while\(\rho(1-\rho)\to0\) as \(\rho\to1\), giving\(a_c\to t=(2-r)/r\) and the stated limit for \(\lambda_c\). For Corollary~\ref{cor:endogenous}, \(A(\theta)\) is increasing and \(A(0)=(1-\rho)^2\).
Therefore
\[
\chi<d\lambda(1-\lambda)(1-\rho)^2
\le d\lambda(1-\lambda)A(\theta)
\]

At every state. Proposition~\ref{prop:target} implies \(k^*(\theta)=2\) everywhere, and
Proposition~\ref{prop:phase} then gives global convergence to zero.

\subsection{Proof of proposition~\ref{prop:defense}}

The average payoff in outcome \((\HH,\HH)\), and \((\LL,\LL)\) is \(2r\), \(1+r\), and \(2\), respectively. Equivalently, average seller profit equals. And as shown in formulas (54)-(55).
\begin{equation}
2+(r-1)\bigl(\ind\{S_1=\HH\}+\ind\{S_2=\HH\}\bigr).
\end{equation}
\begin{equation}
V(a_1,a_2)=2+(r-1)(a_1+a_2)m.
\end{equation}

With \(k\) targeted interfaces, \(V_k=2+(r-1)m(2-k\lambda)\). Defense makes targeting ineffective, so the provider obtains \(V_0-K\). Without defense, it obtains \(V_{k^*}\).
The gross defense benefit as shown in formula (56).
\begin{equation}
V_0-V_{k^*}=(r-1)m\lambda k^*.
\end{equation}

Comparison with \(K\) establishes the result.

\section{Robustness Extensions}
\label{app:robustness}

\subsection{Endogenous targeting with search cost}

\begin{figure*}[t]
  \centering
  \includegraphics[width=.74\textwidth]{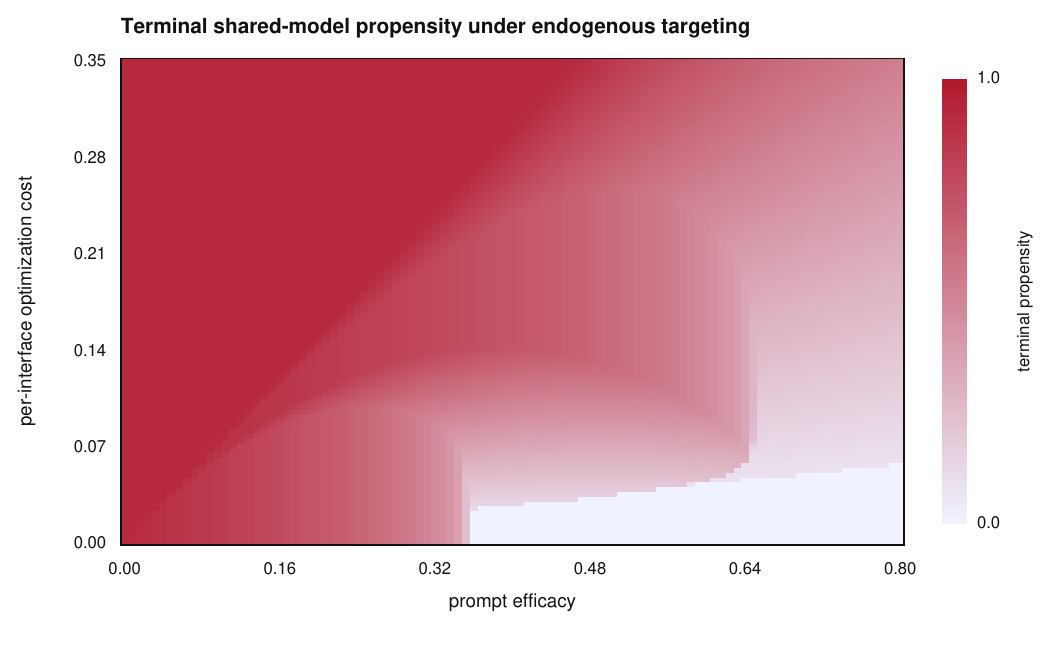}
  \Description{A heatmap of the final shared-model propensity as prompt efficacy and search cost change. The final propensity is low when efficacy is high and cost is low.}
  \caption{Final \(\theta\) under endogenous targeting. We use \(r=1.5\), \(\rho=0.9\), \(d=1\), \(\theta_0=0.6\), 6{,}000 log-odds steps, and step size \(0.02\).}
  \label{fig:phase}
\end{figure*}

Figure~\ref{fig:phase} lets the buyer choose \(k^*(\theta)\) at each state. Search costs can restrict targeting to one interface, leaving the high-price state intact. We update \(z\leftarrow z+0.02\Delta_{k^*(\theta)}(\theta)\) for each efficacy--cost cell. With free search, the transition at \(0.3465\) matches Proposition~\ref{prop:phase}; as \(\chi\) increases, the high-price region expands and develops step-shaped boundaries due to the discrete target count.

\subsection{Provider defense details}

\begin{figure}[htbp]
  \centering
  \includegraphics[width=\columnwidth]{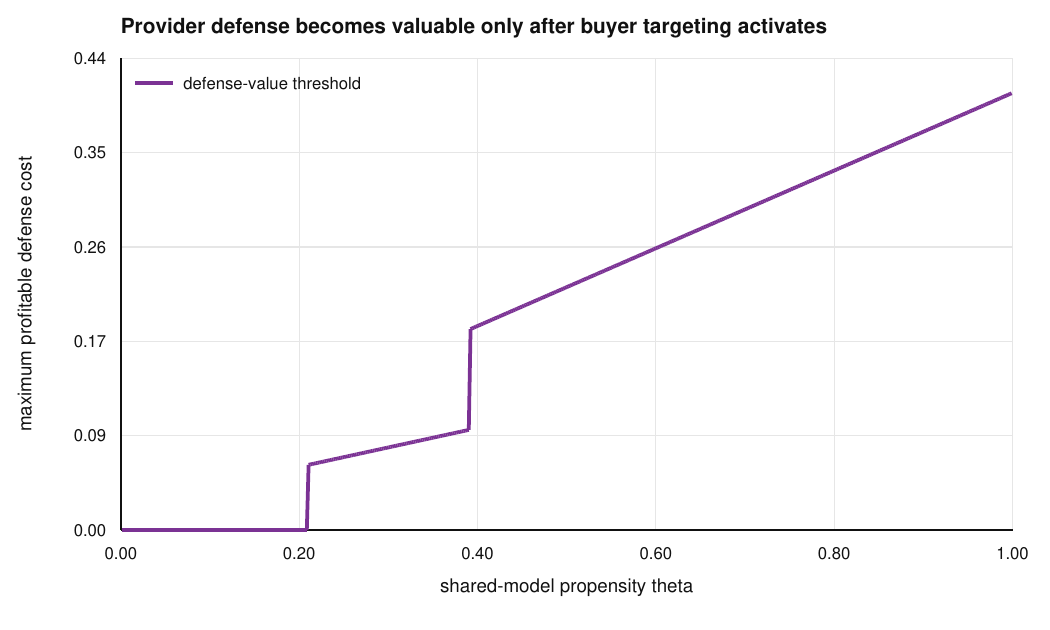}
  \Description{A piecewise increasing curve of the largest defense cost that the provider will pay. It jumps when the buyer starts targeting one and then two interfaces.}
  \caption{Maximum profitable defense cost}
  \label{fig:defense}
\end{figure}

The guardrail in Proposition~\ref{prop:defense} has value only after buyer targeting becomes active. Figure~\ref{fig:defense} shows the resulting threshold. At the baseline, \eqref{eq:activation} gives \(\theta^{(1)}=0.2097\) and \(\theta^{(2)}=0.3915\). The defense threshold is zero below the first value and jumps when each target becomes active. Between the jumps, it rises linearly with \(m(\theta)\). For a fixed target count \(k\), the buyer's gross price reduction as (57).
\begin{equation}
B_k^B=dA(\theta)[1-(1-\lambda)^k],
\end{equation}

While the provider protects as shown in formula (58).
\begin{equation}
B_k^P=(r-1)m(\theta)\lambda k
\end{equation}

In average seller profit. The two benefits differ because the buyer cares about the minimum quote, whereas the provider cares about total seller profit. We make no welfare claim because the stage game has no production cost. A continuous guardrail leaves residual efficacy \(\lambda_s=(1-s)\lambda\) at cost \(K(s)\). The provider then solves as (59).
\begin{equation}
\max_{s\in[0,1]}\;
2+(r-1)m[2-k^*(\theta;\lambda_s)\lambda_s]-K(s).
\end{equation}

The objective is smooth while \(k^*\) is fixed and has a kink when the buyer changes its target count.

\subsection{Proof of Corollary~\ref{cor:transfer}}

\begin{figure}[htbp]
  \centering
  \includegraphics[width=.88\columnwidth]{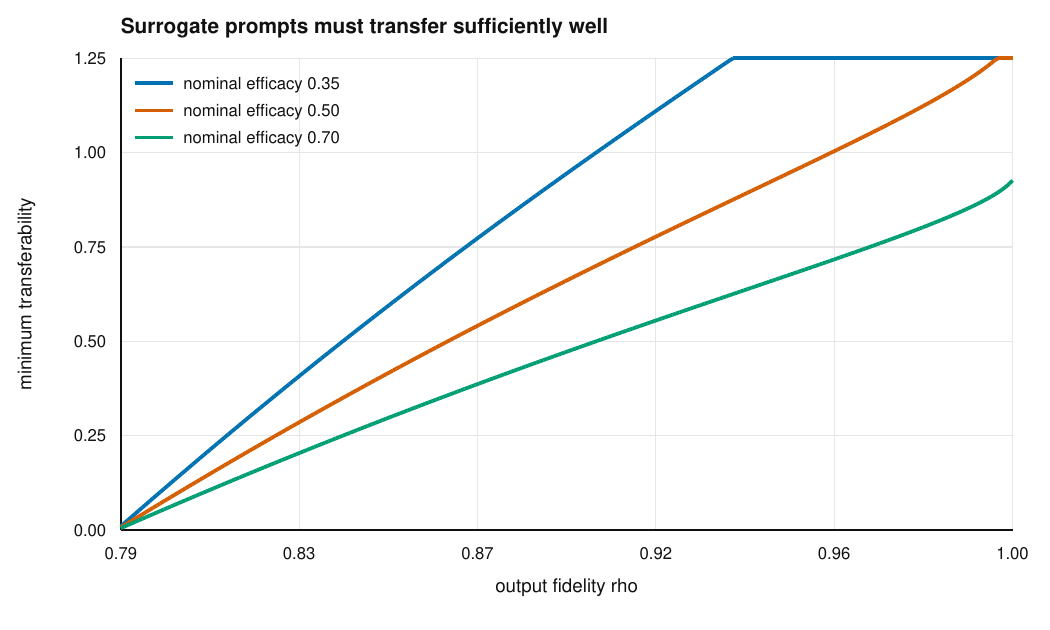}
  \Description{Three increasing curves show the minimum transfer from a surrogate to the seller model. The curves use nominal prompt efficacies of 0.35, 0.50, and 0.70.}
  \caption{Minimum transferability under full targeting}
  \label{fig:transfer}
\end{figure}

Suppose prompts are optimized on a surrogate copy and transfer to the deployed model with probability \(\tau\in[0,1]\). Conditional on a baseline \(\HH\), optimization succeeds with probability \(\lambda\), and that success transfers independently with probability \(\tau\). The probability of conversion is therefore $\lambda_{\mathrm{eff}}=\tau\lambda$. Substituting this expression for \(\lambda\) in Proposition~\ref{prop:phase} gives \(\tau\lambda>\lambda_c\). Solving for \(\tau\) gives \(\tau_c=\lambda_c/\lambda\); feasibility additionally requires \(\tau_c\le1\). Figure~\ref{fig:transfer} shows the analytical threshold. Higher nominal efficacy allows more mismatch, while higher output fidelity requires better transfer.

\subsection{Waiting after two high quotes}

Let \(Q_k=a^kA(\theta)\) be the probability of \((\HH,\HH)\) after targeting \(k\) interfaces. Suppose the buyer may reject that quote pair, pay a one-period delay cost \(w\), and redraw at the same state and target count. If it always waits after \((\HH,\HH)\), its expected cost \(W_k\) satisfies. as shown in formula (60).
\begin{equation}
W_k=(1-Q_k)p_L+Q_k(w+W_k)
=p_L+\frac{Q_kw}{1-Q_k}.
\end{equation}

Waiting is optimal after \((\HH,\HH)\) exactly, as shown in formula (61).
\begin{equation}
w+W_k\le p_H
\quad\Longleftrightarrow\quad
w\le d(1-Q_k).
\end{equation}

We do not feed delayed purchases back into seller profits because doing so would replace, rather than extend, the exact Cao--Hu payoff benchmark.

\section{Finite-Batch Simulation Details}
\label{app:simulation}

The deterministic phase diagram iterates the log-odds update for at most
6{,}000 steps with gain \(0.02\), recomputing \(k^*(\theta)\) at every step.
The stochastic experiment uses \(r=1.5\), \(\rho=0.9\), \(\lambda=0.45\),
\(d=1\), \(\chi=0.08\), \(\theta_0=0.6\), 180 retraining batches, 80 samples per batch, and gain \(0.035\).
For each of 80 seeded paths, the code draws the shared mode, baseline seller outputs, successful directional conversions, and seller payoffs.
It then applies the score in \eqref{eq:ipw}.
The terminal mean is \(0.4127\), with 10th and 90th percentiles \(0.3862\) and \(0.4578\).

\begin{figure}[htbp]
  \centering
  \includegraphics[width=.82\columnwidth]{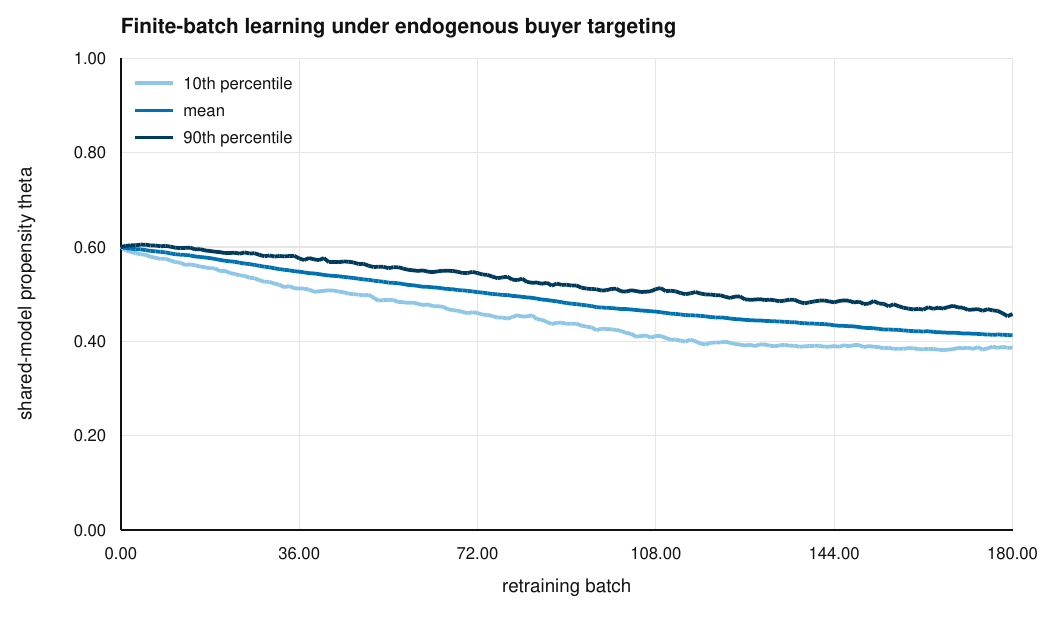}
  \Description{Mean, tenth-percentile, and ninetieth-percentile shared-model propensity over 180 retraining batches, all declining from an initial value of 0.6.}
  \caption{Finite-batch paths with endogenous targeting}
  \label{fig:stochastic}
\end{figure}

\begin{table}[htbp]
\caption{Automated analytical validation.}
\label{tab:validation}
\small
\begin{tabularx}{\columnwidth}{@{}Xr@{}}
\toprule
Check & Result\\
\midrule
Buyer best-response mismatches & 0\\
Critical-efficacy sign mismatches & 0\\
Max.\ benchmark nesting error & \(3.33{\times}10^{-15}\)\\
Min.\ sampled \(\Delta_0-\Delta_1\) & \(8.05{\times}10^{-8}\)\\
Min.\ sampled \(\Delta_1-\Delta_2\) & \(7.66{\times}10^{-8}\)\\
\bottomrule
\end{tabularx}
\end{table}

\section{Edge Cases and Reproducibility}

When \(\lambda=0\), the buyer never pays to target and the Cao--Hu model is recovered.
When \(\rho=1/2\), \(C=0\) and every drift is \(r-2<0\). At \(\theta\in\{0,1\}\), the covariance also vanishes. If \(\chi=0\), the buyer targets both interfaces for every \(\lambda>0\); as \(\chi\to\infty\), it targets neither. At perfect fidelity, full targeting eliminates positive drift only if \(\lambda>2(r-1)/r\).

\section*{AI Use Statement}

In preparing this manuscript, we used generative AI tools to assist with language editing, improving readability and clarity, and suggesting organizational and presentation improvements. All mathematical results, implementations, experiments, and claims were developed, checked, and verified by the authors, who take full responsibility for the accuracy and integrity of the manuscript.

\end{document}